\documentclass[%
 reprint,
superscriptaddress,
 amsmath,amssymb,
 aps,
prb,
]{revtex4-2}
\usepackage{subscript}

\usepackage{graphicx}
\usepackage{dcolumn}
\usepackage[utf8]{inputenc}
\usepackage{newunicodechar}
\newunicodechar{₂}{$_2$}
\usepackage{bm}
\usepackage{hyperref}
\usepackage{soul}

\usepackage{graphicx}
\usepackage{dcolumn}
\usepackage{bm}
\usepackage{amsmath}
\usepackage{amssymb}
\usepackage{color}
\usepackage{hyperref}
\usepackage{siunitx}

\begin{document}


\title{Soft point-contact spectroscopy of the superconducting gap in WBe$_2$}

\author{J. M. Wilegoda Mudalige}
 \affiliation{National High Magnetic Field Laboratory High B/T Facility and Department of Physics,
University of Florida, Gainesville, Florida 32611, USA}
 \author{C. C. Davis}
 \affiliation{National High Magnetic Field Laboratory High B/T Facility and Department of Physics,
University of Florida, Gainesville, Florida 32611, USA}
 \address{Department of Chemistry, Hanover College, Hanover, Indiana 47243, USA}

\author{R. Gazizulin}%
\affiliation{National High Magnetic Field Laboratory High B/T Facility and Department of Physics,
University of Florida, Gainesville, Florida 32611, USA}

\author{C. Huan}%
\affiliation{National High Magnetic Field Laboratory High B/T Facility and Department of Physics,
University of Florida, Gainesville, Florida 32611, USA}


\author{Dominique Laroche}%
\affiliation{National High Magnetic Field Laboratory High B/T Facility and Department of Physics,
University of Florida, Gainesville, Florida 32611, USA}

\author{J. S. Kim}%
\affiliation{Department of Physics,
University of Florida, Gainesville, Florida 32611, USA}

\author{G. R. Stewart}%
\affiliation{Department of Physics,
University of Florida, Gainesville, Florida 32611, USA}

\author{Sangyun Lee}
\email{sangyun.lee@ufl.edu}
\affiliation{National High Magnetic Field Laboratory High B/T Facility and Department of Physics,
University of Florida, Gainesville, Florida 32611, USA}

\date{\today}

\begin{abstract}
The superconducting state of WBe\(_2\) has recently been established through transport and thermodynamic measurements, but its superconducting energy gap has not yet been directly characterized spectroscopically. 
Here, we investigate the superconducting properties of WBe\(_2\) using soft point-contact Andreev-reflection spectroscopy. 
A stable spectroscopic junction exhibits conductance features consistent with Andreev reflection and is reasonably well described within a single-gap Blonder–Tinkham–Klapwijk framework, yielding a low-temperature superconducting gap of approximately 0.14~meV. 
Temperature-dependent measurements reveal a gradual suppression of the gap as $T_c$ is approached. 
Within experimental uncertainty, the low-temperature evolution of the extracted \(\Delta(T)\) is broadly consistent with weak-coupling BCS behavior,
with the corresponding gap ratio (\(2\Delta_0/k_BT_c\)) consistent with the canonical weak-coupling BCS value. These results provide direct spectroscopic characterization of the superconducting gap in WBe\(_2\) and complement the previously established transport and thermodynamic properties of this binary superconductor.
\end{abstract}




\maketitle

\section{\label{sec:Introduction}Introduction}
\
The discovery of superconductivity in transition-metal diborides has renewed interest in how crystal structure and local atomic coordination influence superconductivity in simple binary compounds. High-pressure superconductivity has been reported in MoB$_2$ with a transition temperature as high as 32 K and in WB$_2$ with $T_c$ up to 17 K above 50 GPa \cite{pei2023pressure,lim2022wb2}. Theoretical studies have associated the enhanced superconductivity in these systems with pressure-induced changes in local bonding environments and electron--phonon coupling, suggesting that local structural motifs can play an important role in stabilizing superconductivity in comparatively simple binary materials \cite{Quan2021, Zhou2024}. These results motivate further characterization of structurally related binary compounds to establish their superconducting properties and characteristic energy scales.

Within this broader context, WBe$_2$ provides an interesting comparison. WBe$_2$ crystallizes in the hexagonal $P6_3/mmc$ structure (space group 194), the same space group as WB$_2$, although the two compounds differ in their Wyckoff positions and local atomic coordination \cite{dee2024diboride}. 
Unlike the pressure-induced superconductivity observed in MoB$_2$ and single-crystalline WB$_2$, bulk superconductivity in WBe$_2$ has recently been reported at ambient pressure~\cite{pei2023pressure,lim2022wb2, Kim2025}.
Recent measurements on high-purity arc-melted WBe$_2$ have established a superconducting transition near 1 K through electrical-transport and thermodynamic measurements. 
The superconducting transition is also systematically suppressed by applied magnetic field, providing further evidence for the intrinsic superconducting nature of the low-temperature state~\cite{Kim2025}.
These results establish WBe\(_2\) as a distinct ambient-pressure superconducting member of this family and motivate further characterization of its superconducting energy scales.

Despite the establishment of bulk superconductivity in WBe$_2$, comparatively little is known about its superconducting excitation spectrum. In particular, the magnitude of the superconducting energy gap and its temperature dependence have not yet been experimentally determined. These quantities provide important microscopic information about the superconducting state and allow direct comparison with the expectations of weak-coupling Bardeen--Cooper--Schrieffer (BCS) theory. Determining the gap scale is therefore a natural next step toward a more complete characterization of superconductivity in WBe$_2$ \cite{Tinkham2004}.

Point-contact Andreev-reflection spectroscopy provides a direct means of probing superconducting energy scales through the bias-dependent differential conductance of a normal-metal/superconductor interface \cite{deGennes1963}. The spectra can be analyzed within the Blonder–Tinkham–Klapwijk (BTK) framework to extract a characteristic superconducting gap~\cite{blonder1982transition}. This technique is particularly well suited to low-$T_c$ superconductors, for which the relevant energy scales are typically in the sub-meV range.

In this work, we use soft point-contact spectroscopy to characterize the superconducting energy gap of WBe\(_2\). 
The conductance spectra are analyzed within the BTK framework to determine the gap magnitude and its temperature evolution. We obtain a low-temperature gap of approximately 0.14 meV, with a comparable energy scale observed in an independent junction.
The low-temperature evolution of the extracted \(\Delta(T)\) is broadly consistent with weak-coupling BCS behavior.
These measurements extend the existing transport and thermodynamic characterization of WBe\(_2\) by providing direct spectroscopic information on its superconducting energy scale.

\section{\label{sec:Exp_Details}Experimental Details}

Soft point-contact spectroscopy (Soft PCS) was employed to probe the superconducting energy gap of WBe\textsubscript{2} through the bias-dependent differential conductance~\cite{blonder1982transition,daghero2010probing,Naidyuk2018}.
The WBe\(_2\) samples were prepared and characterized as previously described in~\cite{Kim2025}.
Soft point contacts were formed by placing a small amount of silver (Ag) paste on a polished surface of the sample, with platinum (Pt) wires attached to the Ag contact to provide electrical connections. In contrast to conventional needle-anvil point contacts, the soft-contact configuration minimizes local mechanical pressure at the interface and provides mechanically stable junctions suitable for low-temperature spectroscopic measurements \cite{daghero2010probing}.

The sample assembly was mounted in the inner vacuum chamber (IVC) of a \textsuperscript{3}He cryostat and cooled to a base temperature of approximately 0.3~K. 
Differential-conductance spectra, $G (V) =dI/dV$, were measured as a function of bias voltage at temperatures ranging from the base temperature to temperatures well above the WBe$_2$ superconducting transition. 
All measurements reported in this work were performed in zero applied magnetic field.

\begin{figure}
\vspace{0.5cm}
\includegraphics[width=1\columnwidth]{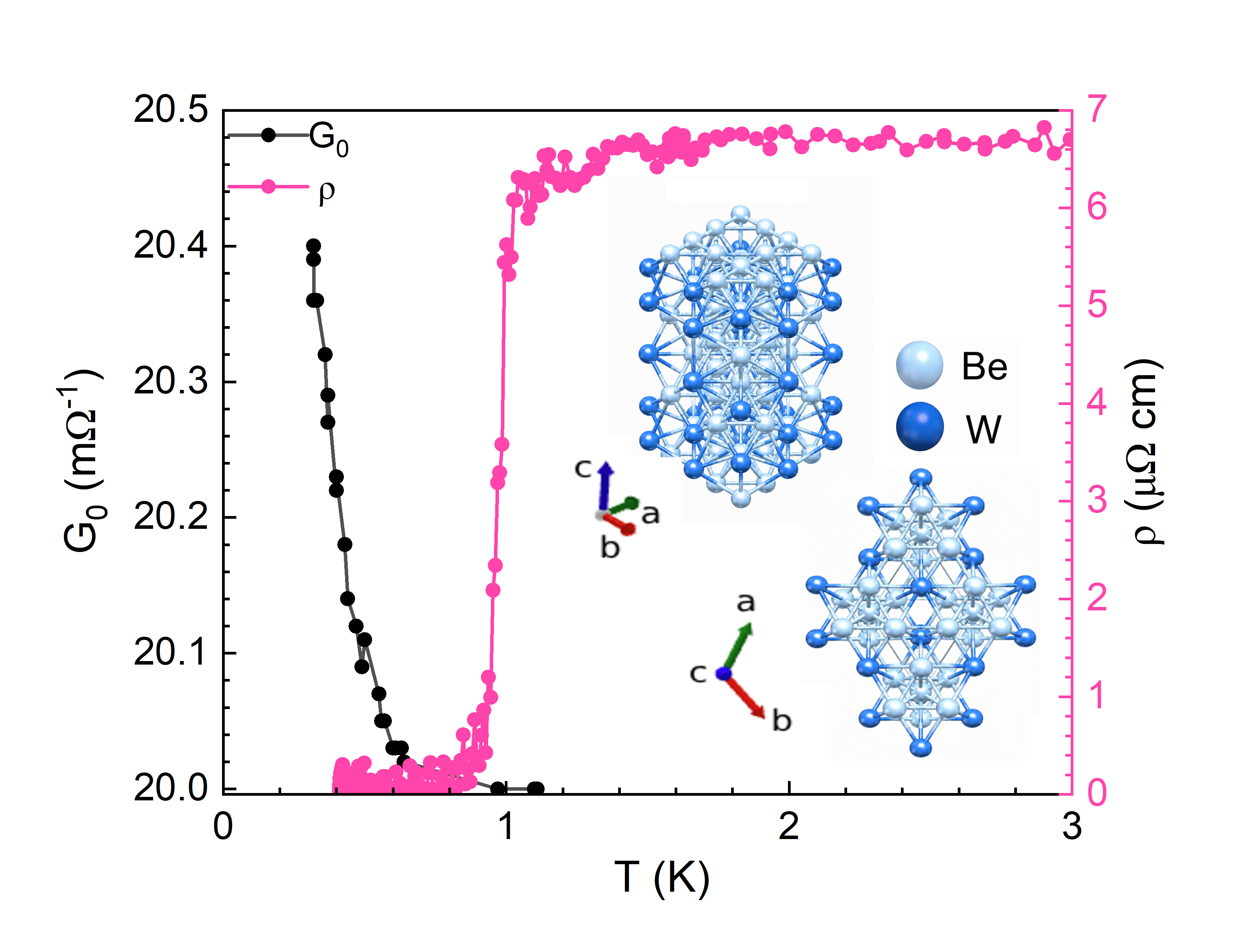}

\caption{\label{fig:rt} 
Temperature dependence of the zero-bias conductance and resistivity in WBe\(_2\). 
The zero-bias conductance obtained from the primary spectroscopic junction decreases progressively on warming toward the superconducting transition. The inset shows the crystal structure of WBe\(_2\)~\cite{MaterialsProject}.}
\end{figure}

\begin{figure}
\centering
\includegraphics[width=1\columnwidth]{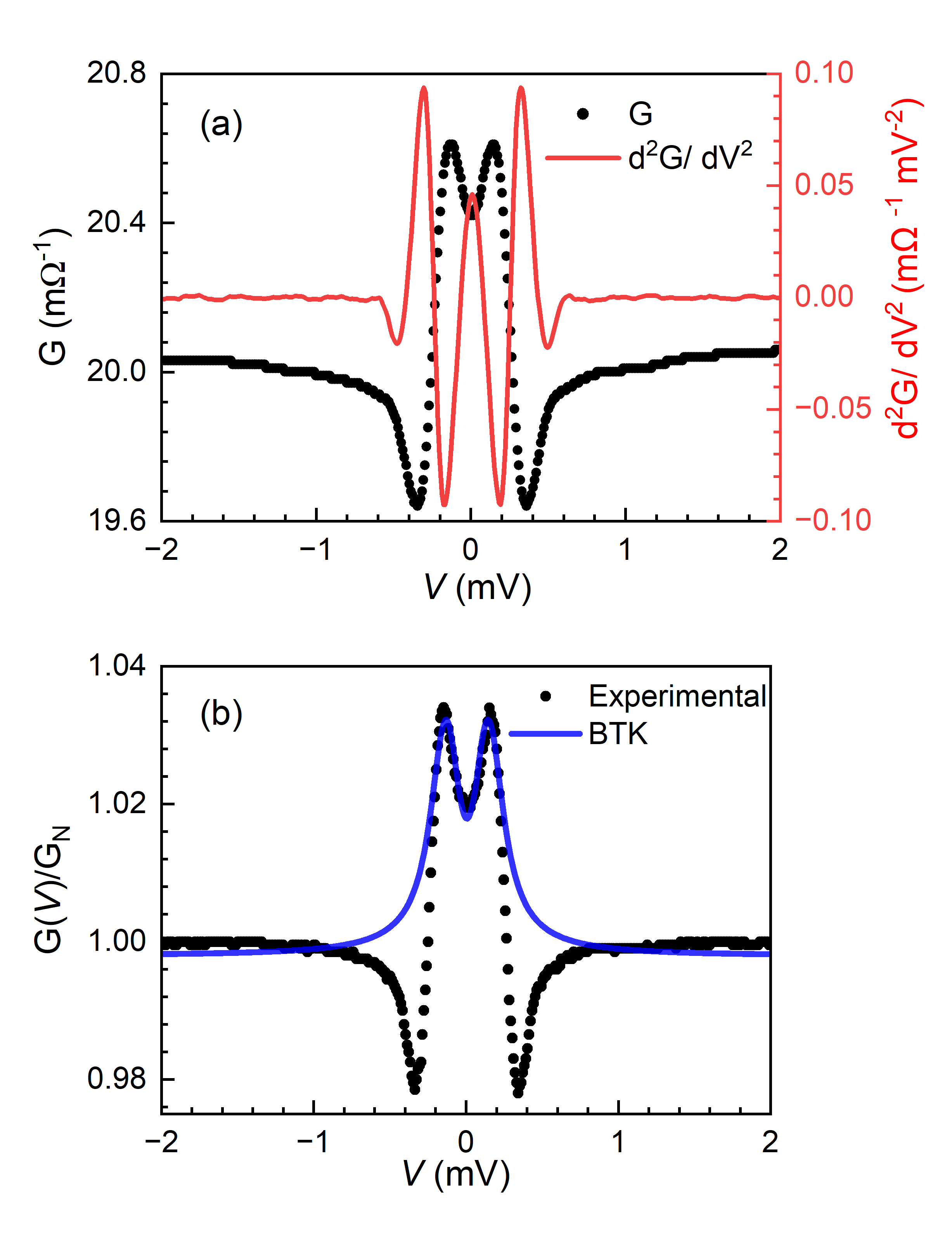}
\caption{\label{fig:fit} 
Representative low-temperature point-contact spectrum of WBe$_2$. 
(a) Differential conductance, $G(V)$, measured as a function of bias voltage at 0.33~K for the primary spectroscopic junction. 
(b) Normalized conductance spectrum together with a fit using the single-gap Blonder--Tinkham--Klapwijk (BTK) model. 
The analysis yields a characteristic superconducting gap of approximately 0.14~meV.
}
\end{figure}

\begin{figure}
\centering
\includegraphics[width=1\columnwidth]{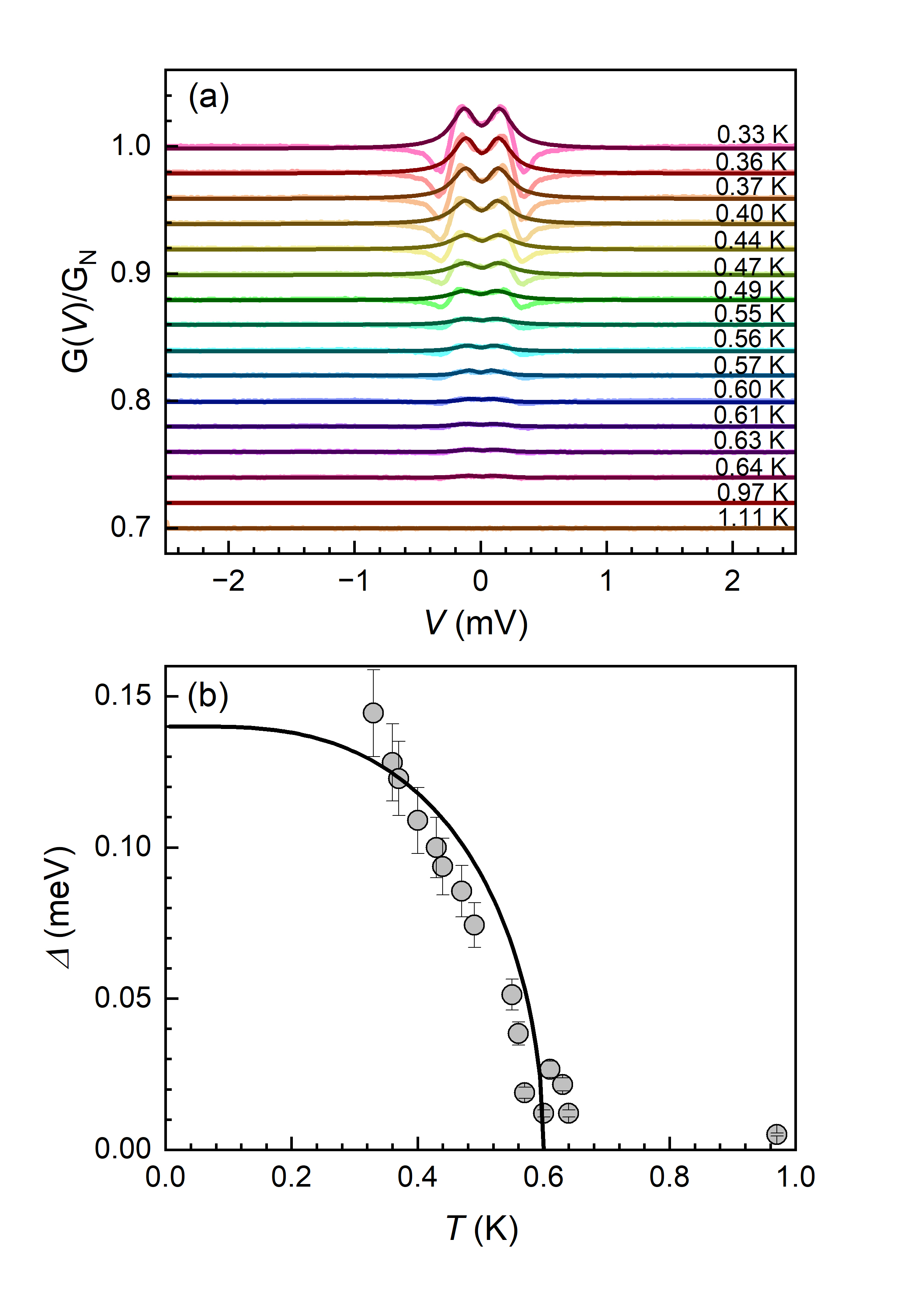}
\caption{\label{fig:temp} 
Temperature evolution of the point-contact conductance and superconducting gap in WBe$_2$. (a) Temperature-dependent normalized differential-conductance spectra obtained from the primary spectroscopic junction. The spectra are vertically offset for clarity. Solid lines represent fits using the single-gap BTK model. The superconducting conductance features gradually weaken with increasing temperature and become strongly suppressed near $T_c$.
(b) Superconducting gap $\Delta(T)$ extracted from the BTK analysis. 
The solid line is shown as a guide illustrating a BCS-like temperature evolution.
}
\end{figure}

\section{\label{sec:res} Results and Discussion}

The inset of Fig.~\ref{fig:rt} shows the crystal structure of WBe$_2$, which crystallizes in the hexagonal $P6_3/mmc$ structure~\cite{Kim2025,MaterialsProject}. 
The superconducting transition of WBe$_2$ has previously been established through transport and thermodynamic measurements, with a transition temperature near 1~K~. 
In Fig.~\ref{fig:rt}, the resistive transition extends from an onset temperature of $T_{c,\mathrm{onset}}\approx1.07$~K to a zero-resistance temperature of $T_{c,\mathrm{zero}}\approx0.86$~K, as reported in Ref.~\cite{Kim2025}.
In the present soft point-contact measurements, the superconducting response is also evident in the temperature dependence of the zero-bias conductance (ZBC), $G_0 \equiv G(V=0)$, shown in Fig.~\ref{fig:rt}.
The ZBC is enhanced at low temperature and decreases progressively upon warming toward the superconducting transition. 
Above $T_c$, the conductance approaches its normal-state behavior. 
This temperature evolution provides an initial indication that the low-bias conductance enhancement observed in the soft PCS is associated with the superconducting state.

Figure~\ref{fig:fit} shows a representative low-temperature differential-conductance spectrum obtained from the primary spectroscopic junction. 
The low-temperature spectrum exhibits pronounced conductance structures within the superconducting energy scale, including symmetric finite-bias features characteristic of Andreev-reflection spectroscopy. 
Such features are consistent with Andreev-reflection processes at a normal-metal/superconductor interface~\cite{daghero2010probing}. 
To quantify the characteristic superconducting energy scale, the normalized conductance was analyzed using the Blonder--Tinkham--Klapwijk (BTK)~\cite{Chen2010}. As shown in Fig.~\ref{fig:fit}(b), the dominant finite-bias spectroscopic features can be reasonably described within a single-gap BTK framework. 
The additional low-bias structure is not fully captured by the simple BTK model and may reflect junction-specific transport contributions~\cite{Sheet2004,Daghero2023}. 
Accordingly, we focus on the characteristic superconducting energy scale associated with the dominant finite-bias features.
The BTK analysis yields a low-temperature superconducting gap of 0.14$\pm$0.01~meV with $Z$ = 0.52 and $\Gamma$ = 0.055~meV.
The ability of a single characteristic gap scale to account for the dominant spectroscopic features provides a simple description of the measured junction. We note, however, that the present point-contact spectra alone do not exclude weak anisotropy of the superconducting gap or more subtle multiband contributions that may not be resolved within the experimental linewidth.
A second independently formed point contact exhibited a broader conductance spectrum but showed reproducible symmetric conductance features near 0.14~meV (see Supplementary Fig.~S1). 
This provides additional evidence that the characteristic energy scale observed in the primary junction is not specific to a single contact.

The temperature evolution of the primary junction is shown in Fig.~\ref{fig:temp}(a). With increasing temperature, the superconducting conductance features gradually broaden and decrease in amplitude before becoming strongly suppressed near $T_c$. The spectra at each temperature were analyzed within the same single-gap BTK framework in order to follow the evolution of the characteristic energy scale. The resulting values of $\Delta(T)$ are plotted in Fig.~\ref{fig:temp}(b). 
The extracted characteristic gap decreases continuously with increasing temperature and becomes very small as the superconducting conductance features are suppressed.

For comparison, Fig.~\ref{fig:temp}(b) also shows the expected temperature dependence for a weak-coupling BCS superconducting gap~\cite{BCS1957,Tinkham2004}.
At lower temperatures, the extracted \(\Delta(T)\) is broadly consistent with the expected BCS-like evolution. At higher temperatures, the superconducting conductance features become strongly suppressed, making the characteristic gap increasingly difficult to resolve reliably.
Taking the low-temperature gap of approximately 0.14~meV as an estimate of $\Delta_0$, and using the onset and zero-resistance transition temperatures, $T_{c,\mathrm{onset}}=1.07$~K and $T_{c,\mathrm{zero}}=0.86$~K, respectively, gives $2\Delta_0/k_B T_c \approx 3.0$--$3.8$. This range encompasses the canonical weak-coupling BCS value of 3.53. The agreement in both the gap scale and its temperature dependence indicates that the measured superconducting energy scale is broadly consistent with weak-coupling BCS behavior.

\section{\label{sec:Conclusion} Conclusion}

In summary, we have characterized the superconducting energy gap of WBe\(_2\) using soft point-contact Andreev-reflection spectroscopy. The spectra are reasonably described within a single-gap BTK framework, yielding a low-temperature superconducting gap of approximately 0.14~meV. 
A comparable energy scale is obtained from an independently formed junction. 
The low-temperature evolution of the extracted \(\Delta(T)\) is broadly consistent with weak-coupling BCS behavior, while the corresponding gap-ratio range encompasses the canonical weak-coupling BCS value.
Together with the previously reported transport and thermodynamic measurements, the present spectroscopy provides a more complete experimental characterization of superconductivity in WBe\(_2\). While weak gap anisotropy or more subtle multiband contributions cannot be excluded by the present measurements, the results establish a quantitative reference for the superconducting gap magnitude and its temperature evolution in this binary compound.

\section*{Acknowledgements} \label{sec:acknowledgements}
    We thank M. W. Meisel for insightful discussions that helped improve the manuscript. 
    This work was performed at the National High Magnetic Field Laboratory High $B/T$ Facility on the campus of the University of Florida. 
    Aspects of this work were supported by funding for the MagLab via NSF DMR-2128556 and the State of Florida. Work at the University of Florida was performed under the auspices of the U.S. National Science Foundation, Division of Materials Research under Contract No. NSF-DMR-2118718.

\bibliography{Main_ref}

\end{document}